\documentclass[runningheads]{llncs}
\usepackage[T1]{fontenc}
\usepackage{amsmath}
\usepackage{graphicx}
\usepackage{dcolumn}% Align table columns on decimal point
\usepackage{bm}% bold math
\usepackage{marvosym}% \Letter: corresponding-author mark
\renewcommand\orcidID[1]{\unskip\textsuperscript{[#1]}}% llncs 2.26 prints ORCID ids full-size; restore small superscript

\begin{document}
\title{Noise-driven ionic transport in single-walled carbon nanotubes}

\author{D.G. Luchinsky\inst{1}\textsuperscript{(\Letter)}\orcidID{0000-0003-4900-2253} \and \\
P.V.E. McClintock\inst{1}\textsuperscript{(\Letter)}\orcidID{0000-0003-3375-045X} \and \\
W.A.T. Gibby\inst{1}\orcidID{0000-0001-5818-7056} \and \\
I.A. Khovanov \inst{2}\orcidID{0000-0002-0372-8457}}

%\author{First Author\inst{1}\orcidID{0000-1111-2222-3333} \and
%Second Author\inst{2,3}\orcidID{1111-2222-3333-4444} \and
%Third Author\inst{3}\orcidID{2222--3333-4444-5555}}

\authorrunning{D.G. Luchinsky et al.}

\institute{School of Physics and Astronomy, Lancaster University, Lancaster LA1 4YB, UK
\email{d.luchinsky@lancaster.ac.uk}\\ \and
School of Engineering, University of Warwick, Coventry, CV4 7AL, UK}

\maketitle              % typeset the header of the contribution
\begin{abstract}
We use all-atom molecular dynamics to study ionic transitions in condensed matter ion channels. In particular, we investigate the effect of ionic Coulomb blockade on the noise-driven transport of both pure and mixed K$^+$ and Na$^+$ ion solutions through a water-filled carbon nanotube. In the mixed-ion case, we study samples of different relative concentrations. The results demonstrate a novel method for quantifying the current and selectivity as functions of channel parameters and external charge, and are thus of importance for potential applications. 


\end{abstract}

\section{Introduction}\label{s:intro}

\noindent In addition to being vital for all living creatures, ion channels are now finding increasing applications in technology. Typically, they conduct specific ions selectively while blocking other kinds of ions. The artificial ion channels being developed are currently less selective than the best of their biological counterparts, but they have the advantage of being, in general, more robust and able to function at higher voltages. A generally biomimetic approach can lead to a diversity of applications (see \cite{Abdullah2025,Li2025} for details).

However, the theory of ion channel function is not well developed, so that the design of artificial channels tends to be based more on experience and judgement, combined with trial-and-error, than on a deep understanding of the underlying physical mechanisms. It is a situation that does not favour the optimisation of channel design, and a case where all-atom molecular dynamics (MD) ``experiments'' offer significant advantages for exploring optimal parameter choices. MD also enables theoretical predictions to be checked, as we describe below.

The specific case that we consider is a carbon nanotube. Filled with water and ions \cite{Aluru2023Fluids,Amiri2017}, it provides a perfect example of ionic conduction in a nano-channel that is currently of widespread interest. It exhibits the correlated transport needed for the enhanced selectivity of particular ions. It is of interest specifically to examine the selection of K$^+$ over Na$^+$ ions in narrow channels \cite{Li2023}.
 
The phenomenon of Coulomb blockade~\cite{Krems:13,Kaufman:15,Feng:16} is believed to underlie the selectivity and conductivity properties of nano-channels. Ionic Coulomb blockade (ICB) is the ion-related counterpart of the electronic Coulomb blockade, which controls transport in single-electron transistors and other quantum devices~\cite{Beenakker1991}. Consequently, both the total electrostatic energy ${\cal{E}}$ and the Coulomb charging energy $U_{\text{c}}$~\cite{Beenakker1991} may significantly exceed the thermal energy:
\begin{equation} \label{eq:ICB_U}
        {\cal{E}}= \frac{(n z q + Q_{\text{ex}})^2}{2 C_{\text{dot}}}=U_c(n z \pm n_{ex})^2, \quad
        U_{\text{c}} = \frac{q^2}{2C_{\text{dot}}} \gg k T \  .
\end{equation}
ICB therefore paves the way to controlling ion transport through the nanotube. Note that, for electronic Coulomb blockade we have $z=1$ and $q=-e$ while, for ICB~\cite{Kaufman:15,Feng:16}, $z=1,2,...$ and the charge can take either positive or negative values, $q=\pm e$, and $n$ is the number of mobile charges; $Q_{\text{ex}}=n_{ex} q$ is an effective externally controlled charge on the channel wall in the ionic case; $n_{ex}$ is a fractional (in the general case) valence of the nanotube charge. 

\begin{figure}
	\centering
	\includegraphics[width=0.7\columnwidth]{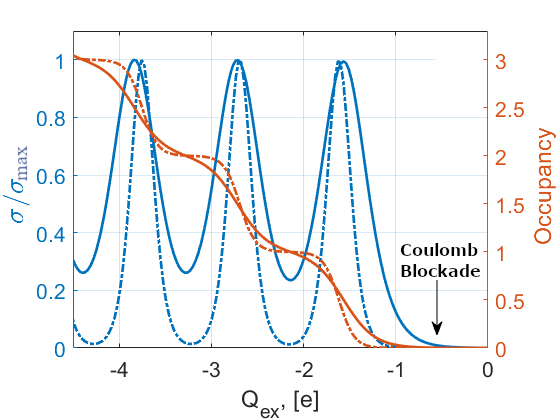}
	\caption{The normalised potassium conductivity (blue lines)
and occupancy, the average number of ions in the nanopore (orange lines) predicted by the statistical theory \cite{Gibby2021} are shown for
$U_c$ = 10.2 $k T$ (dash-dotted lines) and $U_c$ = 3 $k T$ (solid lines) as a function of the nanotube charge $Q_{\text{ex}}$. The charge $Q_{\text{ex}}$ is presented in elementary charge units. The boundary of ICB, where cation transport through the nanopore is forbidden, is shown with an arrow.}
\label{fig1}
\end{figure}

For a given $q$, the potential ${\cal{E}}$ has a parabolic profile. Varying $Q_{\text{ex}}$ results in the intersection of the parabolic profiles and the formation of conduction peaks (see \cite{Gibby2021} for details), at which the number of mobile charges in the channel (occupancy) changes between $n$ and $(n \pm 1)$ (Fig.\ref{fig1}). Between the peaks of ${\cal{E}}$, the channel current is maximal, corresponding to the edges of occupancy steps. Full blockade (i.e. zero conduction at minima) is attained when $U_{\text{c}}\gg 1~k T$, that is, the electrostatic potential is significantly larger than the thermal fluctuations.  The electrostatic effects are much weaker when $U_{\text{c}}\sim \mathcal{O}(1~k T)$ and thermal noise induces some current. A summary of the analytic predictions \cite{Gibby2021} is presented in Fig.~\ref{fig1} and shows that the cation current is blocked for small $Q_{\text{ex}}$, while current oscillations and the corresponding occupancy steps as a function of wall charge occur for larger negative values of $Q_{\text{ex}}$.

ICB theory \cite{Kaufman:15,Feng:16} provides the expression (\ref{eq:ICB_U}) which predicts that the sodium Na$^+$ current in a carbon nanotube could be nearly equivalent to that of potassium, K$^+$. This is to be expected because both ions are monovalent. Similar behaviour was predicted analytically for long channels conducting hydrated ions ~\cite{Kavokine:19}. However, the expression (\ref{eq:ICB_U}) provides a potential profile while the details of thermal motion (fluctuations) of Na$^+$ and K$^+$ are different because the ions have different interactions with water and nanopore atoms and, therefore, different chemical potentials in the bulk and nanopore. These details can be evaluated using a combination of MD and the statistical theory~\cite{Gibby2021}. 

\section{All-atom simulation and statistical theory} \label{s:simul}

\begin{figure}[!h]
  \centering
  \includegraphics[width=0.45\linewidth]{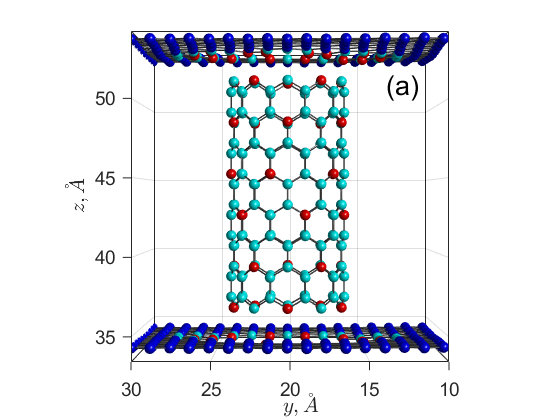}
  \includegraphics[width=0.45\linewidth]{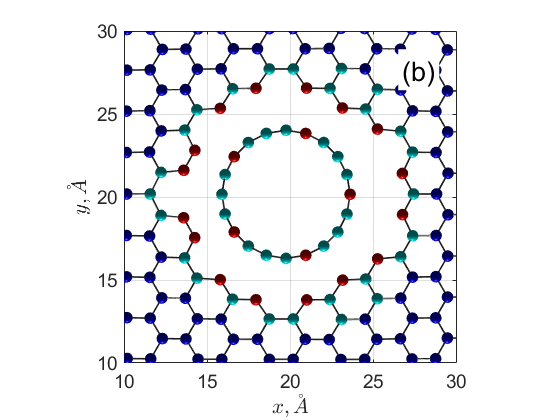}
 \caption{(a) Longitudinal and (b) transverse views showing the structure and charge distribution of the CNT and the graphene sheets. Negatively-charged carbon atoms are coloured red, positively-charged atoms are coloured blue, and neutral atoms are shown in cyan. \label{fig:surfacecharge_SB}}
\end{figure}

\begin{figure}
	\centering
	\includegraphics[width=0.85\columnwidth]{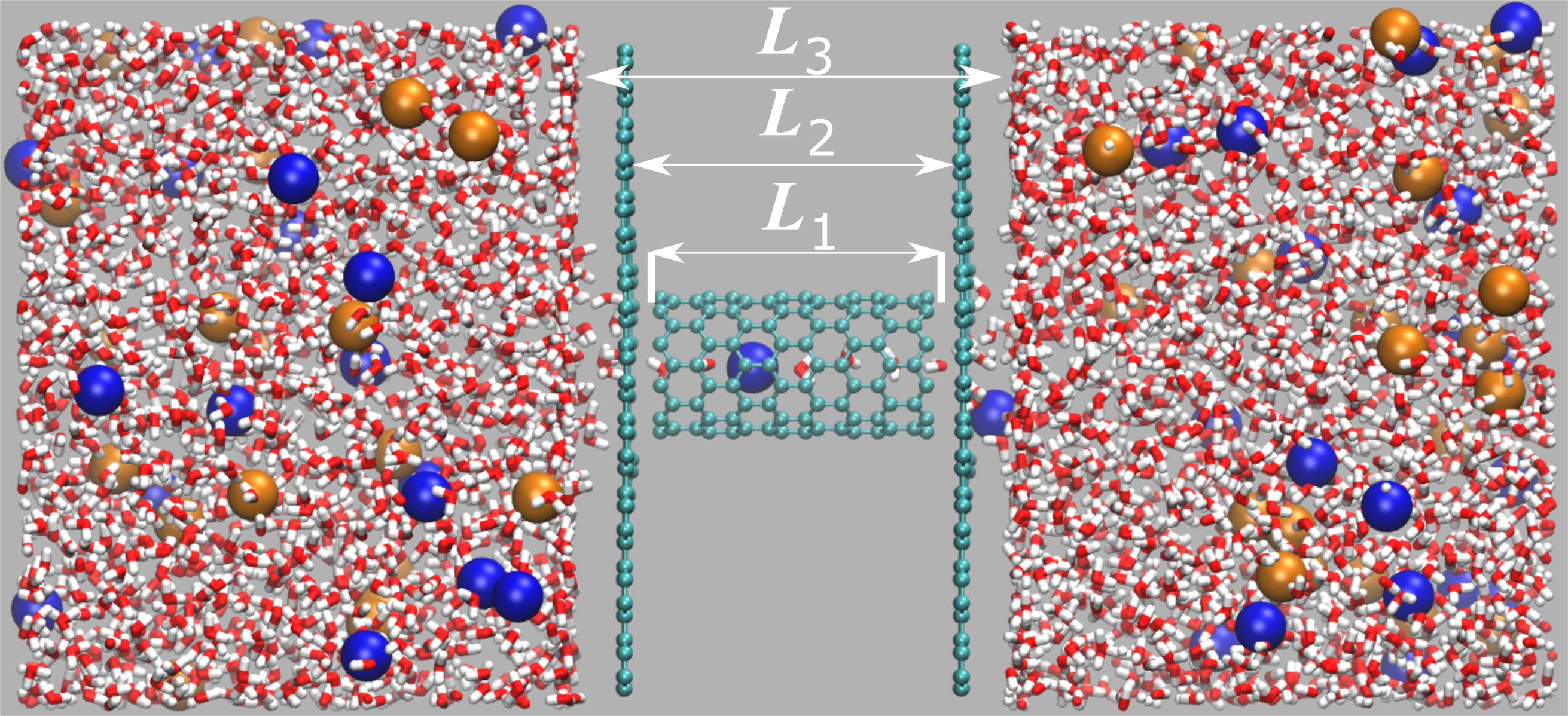}
	\caption{The simulation box includes the CNT, graphene sheets and their bonds (cyan), K$^+$ ions (blue), Cl$^-$ ions (orange), and water molecules with oxygen atom (red) and hydrogen atoms (white). The white arrows indicate the lengths of the CNT ($L_1 = 15.4$ \AA), the distance between the graphene sheets ($L_2 = 19.5$ \AA), and the length of the extended channel including the (effective) mouth on each side ($L_3= 23.5 $ \AA). }
    \label{fig:ICB}
\end{figure}

To study ionic conduction through a carbon nanotube (CNT), we have developed an atomistic model of the system, as shown in Fig.~\ref{fig:surfacecharge_SB}, including graphene sheets, and a CNT connecting two bulk solutions with TIP3P water molecules and ions, as shown in Fig.~\ref{fig:ICB}.
The model was built using J-OCTA software~\cite{jocta2017} and a mixed force field: (i) Amber ~\cite{Amber2023}
for water and ions; and (ii) the DREIDING force field for the graphene sheets and CNT \cite{Mayo1990}.
The simulations were performed with GROMACS software~\cite{Lindahl2001} using the NPT ensemble with a 2\,fs time step. Periodic boundary conditions were applied to the simulation box.  %The corresponding picture of the channel in this case is shown in Fig.~2.
%We verified these picture by using molecular dynamics simulations of the channel represented by the charged carbon nanotube of the shape shown in the Fig.~2 and in a similar arrangement. We conducted numerical simulations of the current in these carbon nanotubes.
Ions are thermally and diffusively coupled to the left and right bulk reservoirs. Each bulk contains a solution containing a mixture of total $S$ ionic species $s$, where $s\in 1,\cdots,S$. The mixture includes cations and anions, and the CNT negative charge excludes the anion from consideration. Therefore, we focus on cations in the discussion below. The system as a whole is characterised by the canonical ensemble with constant total particle number $N_s$, volume $V$ and temperature $T$. The walls of the CNT are charged with the overall charge $Q_\text{ex}$. The charge distribution across atoms of the CNT and the graphene sheets is shown in Fig. \ref{fig:surfacecharge_SB}.  The rim atoms of the graphene nanopore contain a constant charge equal to $-1.92\,e$, and the 24 charged atoms on the CNT were used to vary $Q_{\text{ex}}$.

The entire CNT is treated as a single site for ion binding. During the investigation, we incrementally change $n_{ex}$ and measure the system's response, as in \cite{Kaufman:15,Corry:01}. Note that the uniform charge of the CNT represented in the charged, otherwise neutral, carbon atoms, is a simplification and can be viewed as a {\it conceptual} model. However, recent experiments \cite{Cetindag2026} show that similar charges can be induced on nanopore walls. So, the model could have direct experimental relevance.

The all-atom model was used in two ways. The first approach involved long, resource-intensive MD simulations that mimic a real experiment, in which the ionic current was calculated as the number of ions that passed through the CNT over the duration of the simulation. The second approach provided details from the statistical theory, including estimation of the potential of the mean force in different settings. While both approaches used similar MD setups and settings, the calculations differed fundamentally because the estimation of the potential of the mean force introduced an additional bias. However, both approaches focus on a particle (ion) driven by fluctuations from its surroundings. Thus, both treat ion motion as that of a Brownian particle in a potential. In MD, the fluctuations and potential arise from explicit inter-atom interactions, whereas in statistical theory, the potential is estimated using specific tools, and fluctuations are treated as purely thermal with an intensity $k\,T$.

Let us briefly discuss the main steps in the statistical theory \cite{Gibby2021} as adapted for the setup considered.  The conductance ${\cal{G}}$ of a single-site nanopore is related to the ionic conductivity $\sigma$ via the fluctuation-dissipation relations:
\begin{equation} \label{eq:conductance}
{\cal{G}} = \frac{A}{L} \sigma \qquad \sigma = z~q~D~\chi = z~q^2~D~\frac{\langle \left(\Delta n\right)^2\rangle}{\left(V k T\right)} \ ,
\end{equation}
where  $A$ and $L$  are the surface area and length of the site for the conducting species, $\langle \left(\Delta n \right)^2\rangle$ and $D$ are the occupation variance and diffusivity of the site, $V$ is the volume of the site, and $\chi = \frac{\langle \left(\Delta n \right)^2\rangle}{\left(V k T\right)}$ is the susceptibility \cite{zwanzig2001nonequilibrium}. When a weak external field $\delta\phi$ exists, the average site population is
\begin{equation} \label{eq:n_m_site_perturbed}
\begin{split}
    \left\langle  n  \right\rangle_{\phi} = \sum_{\{ n\}}   n  P(\{ n \},\delta\phi)
        = \left\langle n   \right\rangle + q\delta\phi\chi
\end{split}
\end{equation}
and can be found by expanding the perturbed probability $P(\{ n \},\delta\phi)$ to find the system in a given configuration $\{n\}$ with $n$ ions. Using the general expression provided in Ref.\ \cite{Gibby2021}, the Gibbs energy of the single site is defined by the following expression:
\begin{equation} \label{eq:Gn}
       G(\{n\}) = \mathcal{E}(\{n\}) +kT\ln\left(\frac{n_0!n!}{(x^b)^n}\right) -
 n(\Delta\bar\mu^b+q\delta\phi \alpha ), 
 \end{equation}
and the probability $P(\{ n \})$ is given by
\begin{equation} \label{eq:StatEGCE_perturbed}
\begin{split}
P(\{ n \}) = \mathcal{Z}^{-1} \left( \frac{(x^b)^n}{n_0!n!}\right) 
		\times
\exp\left[\left( n (\Delta \bar\mu^b + q\delta\phi\alpha ) -\mathcal{E}(\{n\})\right)/kT\right], \\
\mathcal{Z} = \sum_{\{n\}} \left( \frac{(x^b)^n}{n_0!n!}\right) 
		\times
\exp\left[\left( n (\Delta \bar\mu^b  + q\delta\phi\alpha ) -\mathcal{E}(\{n\})\right)/kT\right],
\end{split}
\end{equation}
where $\alpha $ is the voltage drop across the binding site,  $\Delta \bar{\mu}^b =\bar{\mu}-\bar{\mu}^c $ is the difference between the pore and bulk excess chemical potentials of the conducting ions \cite{Gibby2021},
 $n$ is the number of ions in the channel at temperature $T$, $n_0$ is the number of empty sites in the channel, $\mathcal{E}(\{n\})$ is the electrostatic energy of the channel defined by (\ref{eq:ICB_U}), and $k$ is Boltzmann's constant.

Our assumption of a weak external field means that it is sufficient to consider the first (from the right in Fig.\,\ref{fig1}) peak and up to 1-ion occupancy of the pore, which forms a two-level system.  Then, the state space $\{n_j\}=\{0\},\{1\}$ consists of the pore being either empty or occupied. To simplify the notation, we introduce subscripts 0 or 1 to denote these two states. As a result, the partition function has the following form:
\begin{align}
    Z&=\exp[-G_0/kT]+\exp[-G_1/kT] \label{eq:Z}
    \\&
    =\exp[-\mathcal{E}_0/kT]+x\exp[-(\mathcal{E}_1-\Delta\bar\mu^*)/kT] \label{eq:Z2}
\end{align}
where terms are defined as above. The parameter $\Delta\bar\mu^*$ is an effective parameter that incorporates two more terms besides $\Delta\bar\mu^b$ introduced above: $\Delta\bar\mu^* = \Delta\bar\mu^b + \Delta U_{LJ} + \Delta U_{pore}$. The 2-nd term on the right-hand side corresponds to the Lennard-Jones interaction of potassium atoms with carbon atoms ($ \Delta U_{LJ}$), while the last term corresponds to the presence of the charged atoms at the pore rims in graphene sheets ($ \Delta U_{pore}$). As shown in \cite{Luchinsky2024}, these terms can be extracted and calculated from a one-dimensional potential of the mean force for the uncharged pore and the uncharged CNT. 

The weak field expansion \cite{Gibby2021} gives the  following equations for the occupancy, the average number of ions on the site:
\begin{equation}
\label{seq:occupancy}
\begin{split}
    \langle n \rangle &= \frac{1}{1+\exp[\Delta G/kT]}
\end{split}
\end{equation}
where $\Delta G$ obtained for $n=0$ takes the form:
\begin{equation}
    \Delta G=U_c(2n_{ex}+1)-\Delta\bar\mu^*-kT\ln(x),
\end{equation}
Here, the first term is defined by (\ref{eq:ICB_U}), $\Delta \bar{\mu}^*$ was discussed above, and $x$ is the mole fraction of a specific ion,  the ratio of the number of that specific ion to the total number of all molecules, in the solution. 
The conductivity $\sigma$ and current $I$ in the system are defined by the expressions
\begin{equation}
    \sigma  =\frac{1}{4} \, \frac{q^2D^c}{2VkT}\,  \text{cosh}^{-2}\left( \frac{\Delta G}{2kT} \right).
\end{equation}
and
\begin{equation}\label{seq:current}
    I=\frac{q^2\pi D^c}{8L kT}\text{cosh}^{-2} \left( \frac{\Delta G}{2kT} \right)  \delta\phi \ , %\mathcal{V}
\end{equation}
respectively. Here $\delta\phi$ is the applied voltage. 
MD simulations provide the ion current, and therefore the values of $D^c$ and $\Delta\bar\mu^*$, while the statistical theory clarifies the contributions of changed and unchanged interactions.  We stress that the expression (\ref{seq:current}) is valid for a single species of ion in the solution.

\subsection{K$^+$ and Na$^+$ ions separately} \label{ss:K$^+$ separated from Na$^+$}

In our first MD ``experiments'', we start by investigating the conduction of either K$^+$ ions, or Na$^+$ ions, alone in the solution. The concentration of each type of ion was the same, and such that the mole fraction was $x=0.008$. A constant electric field of 0.08 V/nm was applied in the $z$-direction, along the nanopore. 

\begin{figure}
	\centering
	\includegraphics[width=0.7\columnwidth]{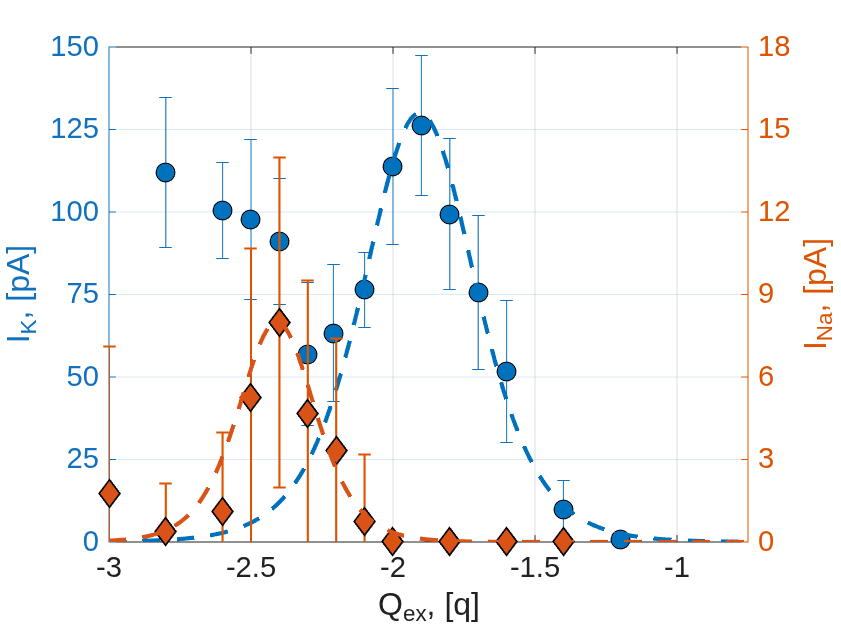}
	\caption{The ion current through the CNT is shown for K$^+$ (blue circles) and Na$^+$ (red rhombs). Note the different ordinate scale for each ion type. The vertical bars indicate statistical uncertainties in the current. The dashed lines are the theoretical curves representing Eq.~(\ref{seq:current}). }
	\label{fig:current}
\end{figure}

The current through the channel for either K$^+$ or Na$^+$ ions is shown as a function of wall charge $Q_{ex}$  in Fig.~\ref{fig:current}. For small $Q_{ex}$, there is a region of Coulomb blockade in accordance with the theory as shown in Fig.%~\ref{fig:ICB}
\ref{fig1}. The first peaks are clearly evident for both the K$^+$ (blue circles) ions and the Na$^+$ (red rhombs) ions, and their theoretical Gaussian shapes are shown by the blue and red dashed curves, respectively; the lines were generated by fitting the current data to Eq.~(\ref{seq:current}). The nonlinear fitting procedure based on minimising least-squares residuals was used only for the current peak, and it found the corresponding minimum residual. The error of fitting is significantly smaller than the statistical uncertainties (the error bars in Fig.~\ref{fig:current}) of the currents $I_K$ and $I_{Na}$. The theoretical expressions describe well the maxima of the current peaks and their widths. Note that the Gaussian shape of the maxima is exactly what is predicted by the statistical theory, which is based on ICB theory.% which shows good agreement with the obtained results, as illustrated in Fig.~\ref{fig:current}. 
The parameters of the statistical theory for  K$^+$ ions are:  $U_K\sim 3.7\, kT$, $\Delta \bar\mu_K^* \sim -15.3\, kT$, and $D_K \sim 10^{-10}$ m$^2$s$^{-1}$. For Na$^+$ the parameters are $U_{Na}\sim 3.7\,  kT$, $\Delta \bar{\mu}_{Na}^* \sim -18.8\,  kT$, and $D_{Na} \sim 0.06 \times 10^{-10} $ m$^2$s$^{-1}$. The value of $C_{\text{dot}} \sim 10^{-19}$\,F was obtained for both systems.

The results show that in a single-species solution, the maximal current of potassium ions through the CNT is 16$\times$ larger than that of sodium. This huge difference is reflected in the values of the theoretical parameters. The potentials, $U_K$ and $U_{Na}$, are defined within ICB theory and must be the same. They are thus unable to account for the current disparity. It is observed that the ion-CNT interaction, effectively accounted for through $\Delta \bar\mu$, plays a crucial role.  In turn, this interaction can be modified by the presence of another ionic species. Next, we consider the more complicated case in which both ion types, K$^+$ and Na$^+$, are simultaneously present in the channel.

\subsection{K$^+$ and Na$^+$ ions combined} \label{ss:K$^+$andNa$^+$}

We consider a solution containing K$^+$ and Na$^+$ ions simultaneously in the simulation box. When we have more than one type of conducting ion, the situation is more complicated but can still be described by Eqs.~(\ref{eq:conductance})--(\ref{eq:Z2}) given above. The population in the pore needs to be averaged over both types of ion inside the pore $\left\langle  n_{s}  \right\rangle_{\delta\phi}$,
 \begin{equation}
         \left\langle  n_{s}  \right\rangle_{\delta\phi} %= \sum_{\{n_j\}}  n_{s} P(\delta\phi)
        = \left\langle n_{s}  \right\rangle \pm \frac{q\delta\phi}{2 kT}\left(\left\langle n_{s}\left(\sum_s z_sn_{s}\right)\right\rangle-\left\langle \sum_s z_sn_{s}\right\rangle \left\langle n_{s}\right\rangle\right) \, .
        \label{eq:nmix}
 \end{equation}
While expression (\ref{eq:nmix}) provides a pathway to the theoretical development, the further steps are less-than-obvious. One obstacle is the description of inter-ion interactions, which can alter CNT properties when one species interacts with the CNT and another approaches. If this interaction is weak, the currents should be close to those in the single-species case, and therefore,  the results of the previous section are applicable.  In the opposite case, we arrive at an unsolved problem: developing a theoretical description of a mixed solution.

\begin{figure}
	\centering
	\includegraphics[width=6cm, height=4.5cm]{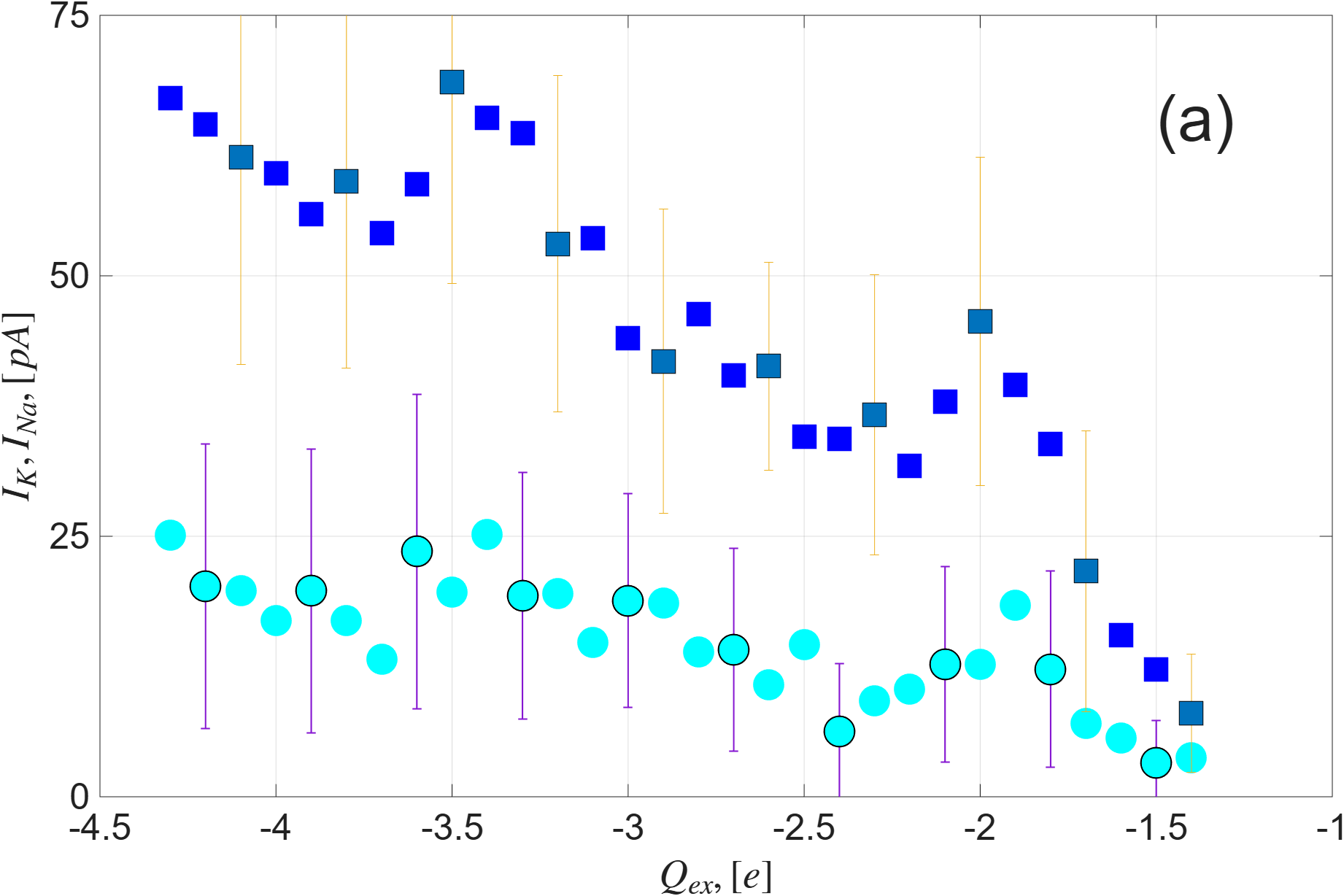}
	\includegraphics[width=6cm, height=4.5cm]{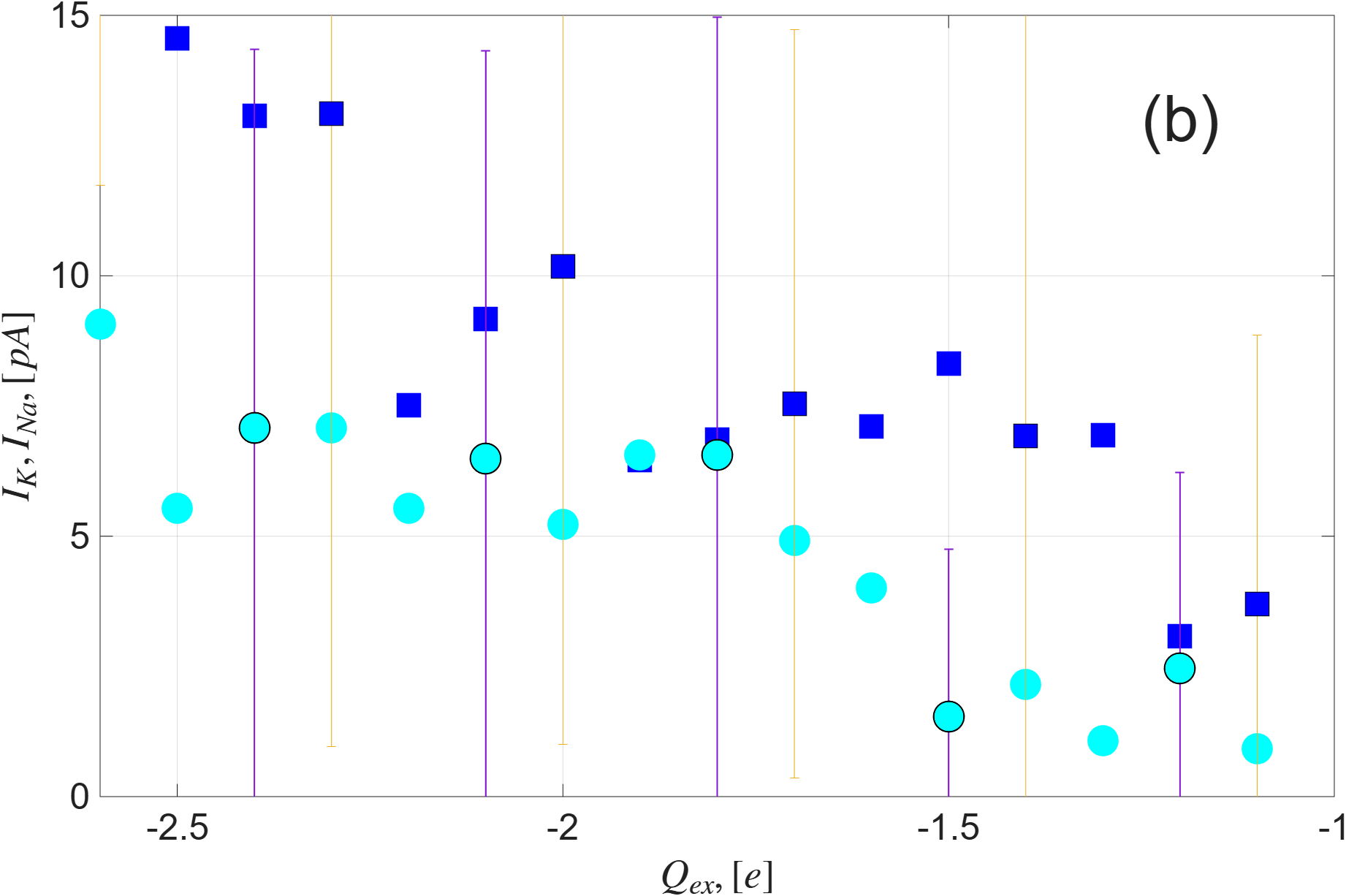}
	\caption{MD conduction currents with a mixture of K$^+$ (blue squares) and Na$^+$ ions (cyan circles) in the pore. (a) With a Na$^+$/K$^+$ ratio of 1.3. The mole fractions of K$^+$ ions and of Na$^+$ ions are approximately 0.01  and 0.013, respectively. (b) With a Na$^+$/K$^+$ ratio of 1.55. The mole fractions of  K$^+$ and Na$^+$ ions are 0.009 and 0.014, respectively.}
	\label{fig:current2}
\end{figure}

In MD, we set the Na$^+$ concentration higher than that of K$^+$. The currents determined for Na$^+$/K$^+$ ratios of 1.3  and 1.55 are shown in Fig.~\ref{fig:current2}  (a) and (b), respectively. In the latter case, we obtained nearly equal currents of K$^+$ and Na$^+$ ions. 

For the relatively small concentration difference with a Na$^+$/K$^+$ ratio of 1.3, the currents of both ions exhibit peaks in the range $Q_{\text{ex} } \in (-2.5 ,-1.5)$ (Fig.~\ref{fig:current2}~(a)). They are similar to those observed for single-species solution (Fig.~\ref{fig:current}), implying that  the single-species theory is applicable. However, for the larger Na$^+$/K$^+$  ratio of 1.55, the picture is different (Fig.~\ref{fig:current2}~(b)). The peaks are invisible. It means that there is then a multi-species interaction that cannot be encompassed by a description in terms of the contributions from individual ion species. A novel theoretical development will be required.

\section{Conclusions}\label{s:conclus}

By combining MD simulations with theoretical analysis, we have demonstrated that the CNT's potassium conductivity exceeds that of sodium in a single-species solution. Additionally, we have shown that the statistical theory based on ICB provides a comprehensive description of ion transport in the nanopore. Therefore, the theory has predictive power for nanopore design. However, extension of this theoretical framework to cover the case of a multi-species solution, where several types of ion are present, remains an unsolved problem.

The MD results for different potassium-to-sodium ratios in the solution paint a complex picture. On the one hand, we can argue that the short CNT is potassium-selective if the potassium concentration exceeds that of sodium. The present theoretical framework is applicable in this case since the ions behave independently and additively. On the other hand, when the sodium concentration exceeds that of potassium, the overall current decreases, and sodium transport begins to dominate, suppressing the potassium ion current. The change in ion transport for varied concentrations is not new. In biological ion channels, the anomalous mole fraction effect, when a small amount of calcium drastically alters the transport of monovalent ions (like \(\text{Na}^{+}\) or \(\text{K}^{+}\)) through a channel~\cite{Gillespie:08b}, or different monovalent ions affect each other's transport \cite{Kaufman:17a} are well known. However, understanding of the anomalous mole fraction effect remains limited. The CNT offers a simpler model for understanding such phenomena leading, potentially, to a comprehensive description of the anomalous mole fraction effect.

%\subsection*{References}


\begin{thebibliography}{10}
\providecommand{\url}[1]{\texttt{#1}}
\providecommand{\urlprefix}{URL }
\providecommand{\doi}[1]{https://doi.org/#1}

\bibitem{Abdullah2025}
Abdullah, J., Andrade, M.C., Zhulficar, Z., Berrens, M., Li, Z., Azom, G., Yao,
  Y.C., Rizer, Z., Li, Y., Zhao, S., Pham, T.A., Wang, Y., Noy, A.: Ion
  transport in carbon nanotube porins with a {pH}-switchable entrance gate.
  Nano Lett.  \textbf{25}(46),  16421--16426 (2025)

\bibitem{Li2025}
Li, P., Galek, P., Grothe, J., Kaskel, S.: Carbon-based iontronics: current
  state and future perspectives. Chem. Sci.  \textbf{16}(17),  7130--7154
  (2025)

\bibitem{Aluru2023Fluids}
Aluru, N.R., Aydin, F., Bazant, M.Z., et~al.: Fluids and electrolytes under
  confinement in single-digit nanopores. Chem. Rev.  \textbf{123}(6),
  2737--2831 (2023)

\bibitem{Amiri2017}
Amiri, H., Shepard, K.L., Nuckolls, C., Hern{\'a}ndez~S{\'a}nchez, R.:
  Single-walled carbon nanotubes: mimics of biological ion channels. Nano Lett.
   \textbf{17}(2),  1204--1211 (2017)

\bibitem{Li2023}
Li, J., Du, L., Kong, X., Wu, J., Lu, D., Jiang, L., Guo, W.: Designing
  artificial ion channels with strict {K}$^+$/{N}a$^+$ selectivity toward
  next-generation electric-eel-mimetic ionic power generation. Natl. Sci. Rev.
  \textbf{10}(12),  nwad260 (2023)

\bibitem{Krems:13}
Krems, M., {Di Ventra}, M.: Ionic {C}oulomb blockade in nanopores. J. Phys.:
  Condens. Matter  \textbf{25},  065101 (2013)

\bibitem{Kaufman:15}
Kaufman, I.{\relax Kh}., McClintock, P.V.E., Eisenberg, R.S.: Coulomb blockade
  model of permeation and selectivity in biological ion channels. New J. Phys.
  \textbf{17}(8),  083021 (2015)

\bibitem{Feng:16}
Feng, J., Liu, K., Graf, M., Dumcenco, D., Kis, A., {Di Ventra}, M., Radenovic,
  A.: Observation of ionic {C}oulomb blockade in nanopores. Nat. Mater.
  \textbf{15}(8),  850--855 (2016)

\bibitem{Beenakker1991}
Beenakker, C.W.J.: Theory of {C}oulomb-blockade oscillations in the conductance
  of a quantum dot. Phys. Rev. B  \textbf{44}(4),  1646--1656 (1991)

\bibitem{Gibby2021}
Gibby, W.A.T., Barabash, M.L., Guardiani, C., Luchinsky, D.G., McClintock,
  P.V.E.: Physics of selective conduction and point mutation in biological ion
  channels. Phys. Rev. Lett.  \textbf{126}(21),  218102 (2021)

\bibitem{Kavokine:19}
Kavokine, N., Marbach, S., Siria, A., Bocquet, L.: Ionic {C}oulomb blockade as
  a fractional {W}ien effect. Nat. Nanotechnol.  \textbf{14},  573--578 (2019)

\bibitem{jocta2017}
JSOL Corp.: User's Manual, J-OCTA Overview, J-OCTA 4.0 (2018),
  \url{http://www.j-octa.com/}

\bibitem{Amber2023}
Case, D.A., et~al.: Amber 2023 {R}eference {M}anual. University of California,
  San Francisco (2023)

\bibitem{Mayo1990}
Mayo, S.L., Olafson, B.D., {Goddard III}, W.A.: {DREIDING}: a generic force
  field for molecular simulations. J. Phys. Chem.  \textbf{94}(26),  8897--8909
  (1990)

\bibitem{Lindahl2001}
Lindahl, E., Hess, B., van~der Spoel, D.: {GROMACS} 3.0: a package for
  molecular simulation and trajectory analysis. J. Mol. Model.  \textbf{7}(8),
  306--317 (2001)

\bibitem{Corry:01}
Corry, B., Allen, T.W., Kuyucak, S., Chung, S.H.: Mechanisms of permeation and
  selectivity in calcium channels. Biophys. J.  \textbf{80}(1),  195--214
  (2001)

\bibitem{Cetindag2026}
Cetindag, S., Pendse, A., Rehak, P., Koverga, V., Selvaraj, S.C., Dandu, N.K.,
  Jafari, R., Castellano, R.J., Howard, M., Wang, K., Yi, J., Praino, R.F.,
  Liu, L., Ngo, A.T., Kral, P., Kim, S., Shan, J.W.: Anomalous ultrafast
  lithium-ion transport through boron nitride nanotube membranes. Nat.
  Nanotechnol.  \textbf{21}(6),  831--838 (2026).
  \doi{10.1038/s41565-026-02182-5}

\bibitem{zwanzig2001nonequilibrium}
Zwanzig, R.: Nonequilibrium Statistical Mechanics. Oxford University Press,
  Oxford (2001)

\bibitem{Luchinsky2024}
Gibby, W.A.T., Barabash, M.L., Khovanov, I.A., Luchinsky, D.G., McClintock,
  P.V.E.: Ionic {C}oulomb blockade controls the current in a short narrow
  carbon nanotube. J. Chem. Phys.  \textbf{161}(5),  054710 (2024).
  \doi{10.1063/5.0210853}

\bibitem{Gillespie:08b}
Gillespie, D., Boda, D.: The anomalous mole fraction effect in calcium
  channels: a measure of preferential selectivity. Biophys. J.  \textbf{95}(6),
   2658--2672 (2008)

\bibitem{Kaufman:17a}
Kaufman, I.{\relax Kh}., Fedorenko, O.A., Luchinsky, D.G., Gibby, W.A.T.,
  Roberts, S.K., McClintock, P.V.E., Eisenberg, R.S.: Ionic {C}oulomb blockade
  and anomalous mole fraction effect in the {NaChBac} bacterial ion channel and
  its charge-varied mutants. EPJ Nonlinear Biomed. Phys.  \textbf{5}, ~4
  (2017). \doi{10.1051/epjnbp/2017003}

\end{thebibliography}
\end{document}